\documentclass[preprint,5p,times]{elsarticle}

\usepackage[T1]{fontenc}
\usepackage{graphicx}%
\usepackage{multirow}%
\usepackage{amsmath,amssymb,amsfonts}%
\usepackage{amsthm}
\usepackage[title]{appendix}%
\usepackage{xcolor}%
\usepackage{textcomp}%
\usepackage{manyfoot}%
\usepackage{booktabs}%
\usepackage{algorithm}%
\usepackage{algorithmicx}%
\usepackage{algpseudocode}%
\usepackage{listings}%

\usepackage[hyperindex,breaklinks]{hyperref}

\newtheorem{proposition}{Proposition}

\newtheorem{corollary}{Corollary}

\hypersetup{linkcolor=red, citecolor=red, colorlinks=true}

\journal{--}

\begin{document}

\begin{frontmatter}
\title{Reactivation of Forbidden Patterns in Parrondian Chaotic Maps}

\author[1]{Marcelo S. Souza}
\author[1,2]{Erveton P. Pinto}
\author[3]{Rone N. da Silva}
\author[1]{Gabriel H. U. Scudlarek}
\author[4,5]{Sílvio M. Duarte~Queirós}
\author[4]{Marcelo A. Pires}

\affiliation[1]{
  organization={Universidade Federal do Amapá},
  city={Macapá},
  postcode={68903-419},
  state={AP},
  country={Brasil}
}

\affiliation[2]{
  organization={Centro de Desenvolvimento Sustentável, Universidade de Brasília},
  city={Brasília},
  postcode={70910-900},
  state={DF},
  country={Brasil}
}

\affiliation[3]{
  organization={Secretaria Municipal de Educação de Gurupá},
  city={Gurupá},
  postcode={68300-000},
  state={PA},
  country={Brasil}
}

\affiliation[4]{
  organization={Centro Brasileiro de Pesquisas Físicas},
  city={Rio de Janeiro},
  postcode={22290-180},
  state={RJ},
  country={Brasil}
}

\affiliation[5]{
  organization={Instituto Nacional de Ciência e Tecnologia de Sistemas Complexos},
  city={Rio de Janeiro},
  postcode={22290-180},
  state={RJ},
  country={Brasil}
}

\begin{abstract}
The analysis of ordinal patterns (OPs) provides a robust  framework for 
nonlinear time series analysis by focusing on the relative order between values rather than on the raw data per se. In turn, Parrondian chaotic maps (PCMs) are nonautonomous nonlinear dynamical systems  in which the alternation between ordered states can yield chaos and vice-versa. We apply, for the first time, the OP method to characterize the temporal evolution generated by PCMs. Our results reveal an unexpected phenomenon: parameter switching reactivates  ordinal patterns in the composite PCM  that are forbidden in the isolated individual maps.
\end{abstract}

\begin{keyword}
Chaotic Parrondo Paradox \sep 
Time series \sep 
Entropy \sep 
Absent Patterns
\end{keyword}

\end{frontmatter}


\section{Introduction}\label{sec:intro}

The Parrondo paradox describes the counterintuitive emergence of favorable macroscopic behavior from the temporal alternation of individually unfavorable strategies~\cite{harmer2002review,abbott2010asymmetry,harmer1999losing}. Deterministic counterparts have established that temporal alternation can likewise produce complex dynamical properties  absent from the isolated systems~\cite{bucolo2002does,kocarev2002lyapunov,almeida2005can,boyarsky2005randomly,maier2010switching,canovas2013revisiting}. In particular, alternating nonlinear maps can induce both chaos suppression and chaos creation by means of the chaotic Parrondo Paradox~\cite{pires2026chaos}. Related switching mechanisms have also been extensively investigated in quantum~\cite{lai2020parrondo,pires2020quantum,ximenes2024parrondo} and biological systems~\cite{cheong2019paradoxical,wen2024parrondo}.

To characterize deterministic dynamics, a powerful    method is provided by ordinal-pattern analysis~\cite{bandt2002permutation}. Instead of using raw amplitudes, ordinal analysis records the relative mathematical ordering of consecutive observations. This   method has found broad applications~\cite{riedl2013practical,leyva202220,amigo2023ordinal,pessa2021ordpy} across many areas such as physical systems~\cite{voltarelli2026interpretable,fuentealba2025permutation,gancio2025identifying}, 
synchronization~\cite{leyva2025local}, 
hydrology~\cite{mihailovic2025permutation}, epidemiology~\cite{fernandes2021predictability}, chemical dynamics~\cite{abram2025atom}, atmospheric science~\cite{shu2024estimating}, biological signals~\cite{gancio2024permutation,platakis2025review}, financial data~\cite{zunino2009forbidden,suriano2025information,pinto2025cryptocurrency}, engineering~\cite{wang2023role}, 
extreme events~\cite{das2024complexity,leo2026ordinal}
and machine learning~\cite{sepulveda2024applications}.

In chaotic maps, not all ordinal patterns are dynamically allowed. For instance, the ordinal pattern defined by a three-step decreasing sequence ($x_t > x_{t+1} > x_{t+2}$ corresponding to the permutation $321$) is impossible for the conventional logistic map. Such a forbidden pattern is not a numerical artifact, nor does it depend on finite sampling; it is a rigorous constraint~\cite{amigo2006order,amigo2007true}.

Until now, the research areas of Parrondian chaotic maps and Bandt-Pompe ordinal-pattern theory 
have remained largely disconnected. We address this gap.
The paper is organized as follows: 
Section~\ref{sec:model} presents our model and methods, 
Section~\ref{sec:results} and 
Section~\ref{sec:disc} provide results and discussion, respectively. 
Section~\ref{sec:finalremarks} provides our concluding remarks.

\section{Model and Methods}\label{sec:model}

To investigate the dynamical consequences of temporal parameter switching, we employ the logistic map~\cite{may1976simple}, a paradigmatic model in chaos theory~\cite{stumpf2026fifty,rogers2022chaos,munch2022rethinking}.  

\subsection{Conventional Logistic Map}
The autonomous logistic map~\cite{may1976simple,stumpf2026fifty} governs the evolution of a discrete-time state variable $x_t \in [0, 1]$ via a single control parameter $r$, representing the growth rate:
\begin{align}\label{eq:conventional_map}
    x_{t+1} &= r x_t (1 - x_t),
\end{align}
where $r \in [0, 4.0]$ and $t = 0, 1, 2, \dots$ denotes the discrete time step.

\subsection{Alternating Logistic Map}
To model periodically varying environmental conditions, we consider a nonautonomous, alternating logistic map
~\cite{maier2010switching,canovas2013revisiting}. The control parameter is no longer static; rather, it oscillates between two distinct values, $r_A$ and $r_B$, at each time step,
\begin{align}\label{eq:altlogistic} 
x_{t+1} &= r_t x_t(1-x_t),
\\
\label{eq:alternating_parameter}
r_t &= 
\begin{cases}
r_A, & t\ \text{even},\\
r_B, & t\ \text{odd}.
\end{cases}
\end{align}
where the time-dependent parameter $r_t$ follows a cycle between harsh and favorable environmental conditions~\cite{maier2010switching}. 
Stroboscopically observed over an even number of steps, this alternation generates an effective composite map $x_{t+2} = f_{r_B}(f_{r_A}(x_t))$.

\subsection{Lyapunov Exponent}
The Lyapunov exponent $\lambda$ quantifies the exponential asymptotic divergence of infinitesimally close trajectories, serving as a    signature of deterministic chaos when $\lambda > 0$. For a discrete-time map $x_{t+1} = f(x_t)$ evaluated over $T$ iterations, this   exponent is computed as
\begin{align}\label{eq:lyapunov_def}
    \lambda &= \lim_{T \to \infty} \frac{1}{T} \sum_{t=1}^{T} \ln \left| \frac{dx_{t+1}}{dx_t} \right|.
\end{align}

\subsection{Permutation Entropy}

Following Ref.~\cite{bandt2002permutation}
consider an embedding dimension $d$ and  consecutive state vectors
\begin{align}\label{eq:state_vectors}
    X_t &= (x_t, x_{t+1}, \dots, x_{t+d-1}).
\end{align}
The elements of $X_t$ are arranged in ascending order, and the unique index permutation defines the ordinal pattern $\pi_i$. For an embedding dimension of $d=3$, the state space spans exactly $d! = 6$ admissible ordinal patterns.

Let $p(\pi_i)$ represent the relative frequency (empirical probability) of the $i$-th ordinal pattern observed along the trajectory. The normalized permutation entropy is defined  by:
\begin{align}\label{eq:permutation_entropy}
    H &= -\frac{1}{\log_2(d!)} \sum_{i=1}^{d!} p(\pi_i) \log_2 p(\pi_i).
\end{align}
This measure quantifies the informational unpredictability of a time series by analyzing the relative frequencies of its local ordinal microstates. 


\subsection{Number of Absent Patterns (NAP)}
The number of absent patterns (NAP) has emerged as a fundamental structural quantifier following the demonstration that some deterministic chaotic systems  can exhibit forbidden ordinal patterns~\cite{amigo2006order,amigo2007true}. A specific permutation is classified as absent or forbidden if its empirical probability vanishes identically, $p(\pi_i) = 0$. 
The NAP is defined as the absolute count of these unobserved microstates:
\begin{align}\label{eq:nap}
    \text{NAP} &= \sum_{i=1}^{d!} I(p(\pi_i) = 0),
\end{align}
where $I(\cdot)$ is the indicator function, which evaluates to $1$ if the condition is satisfied and $0$ otherwise.

\section{Results}\label{sec:results}

\begin{figure*}[!htb]
    \centering
    \includegraphics[width=0.99\linewidth]{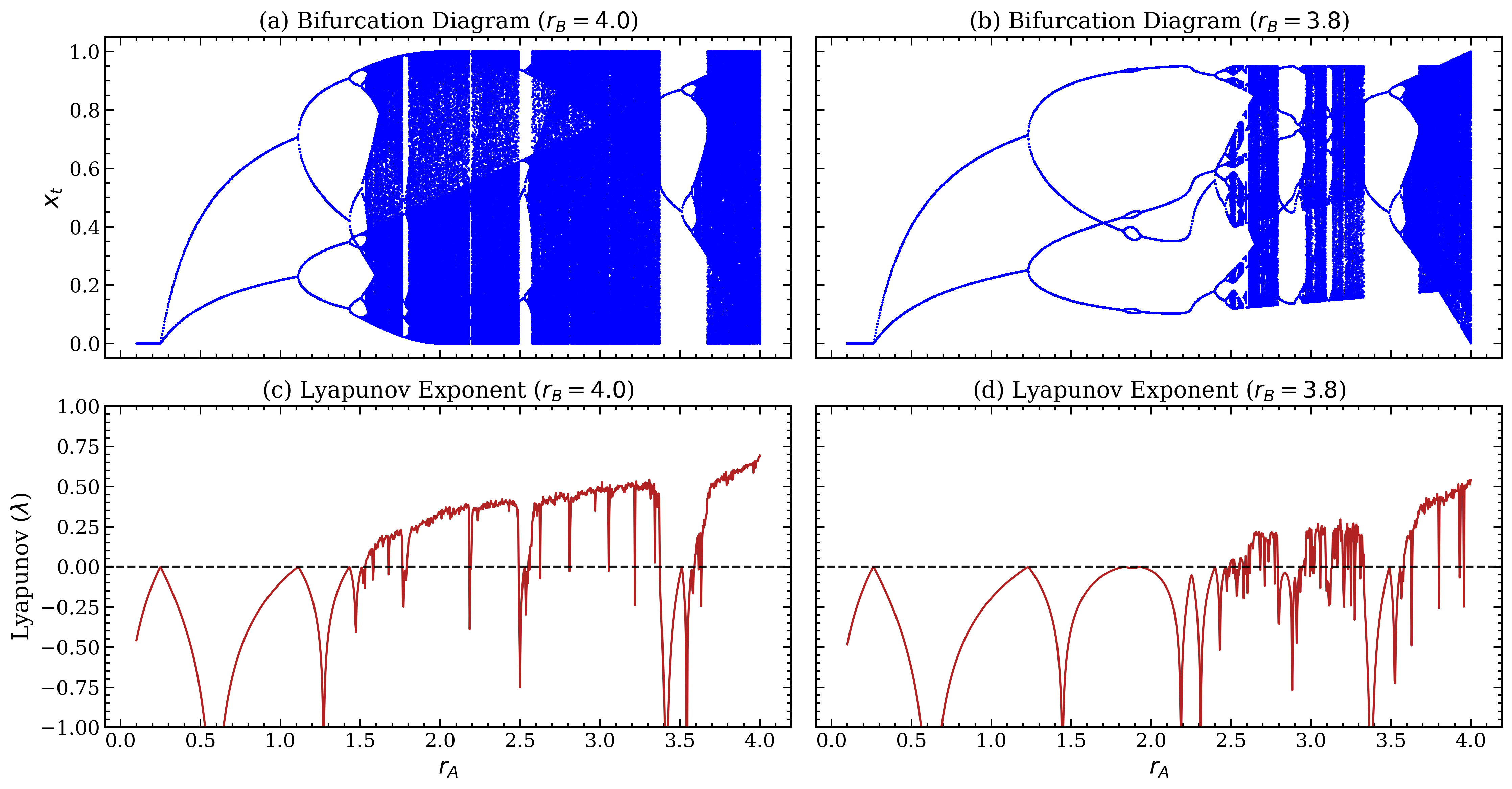}
    \caption{Bifurcation diagrams (a), (b) and Lyapunov exponents $\lambda$ (c), (d) for the alternating maps underlying the chaotic Parrondo paradox (CPP). The bifurcation parameter $r_A$ is varied across $[0.1, 4.0]$ while $r_B$ is held fixed at $4.0$ (left column) and $3.8$ (right column). The dashed lines in (c) and (d) indicate $\lambda = 0$, demarcating the transition between stability and chaos.}
    \label{fig:bifdiag}
\end{figure*}

\begin{figure*}[!htb]
    \centering
    \includegraphics[width=0.99\linewidth]{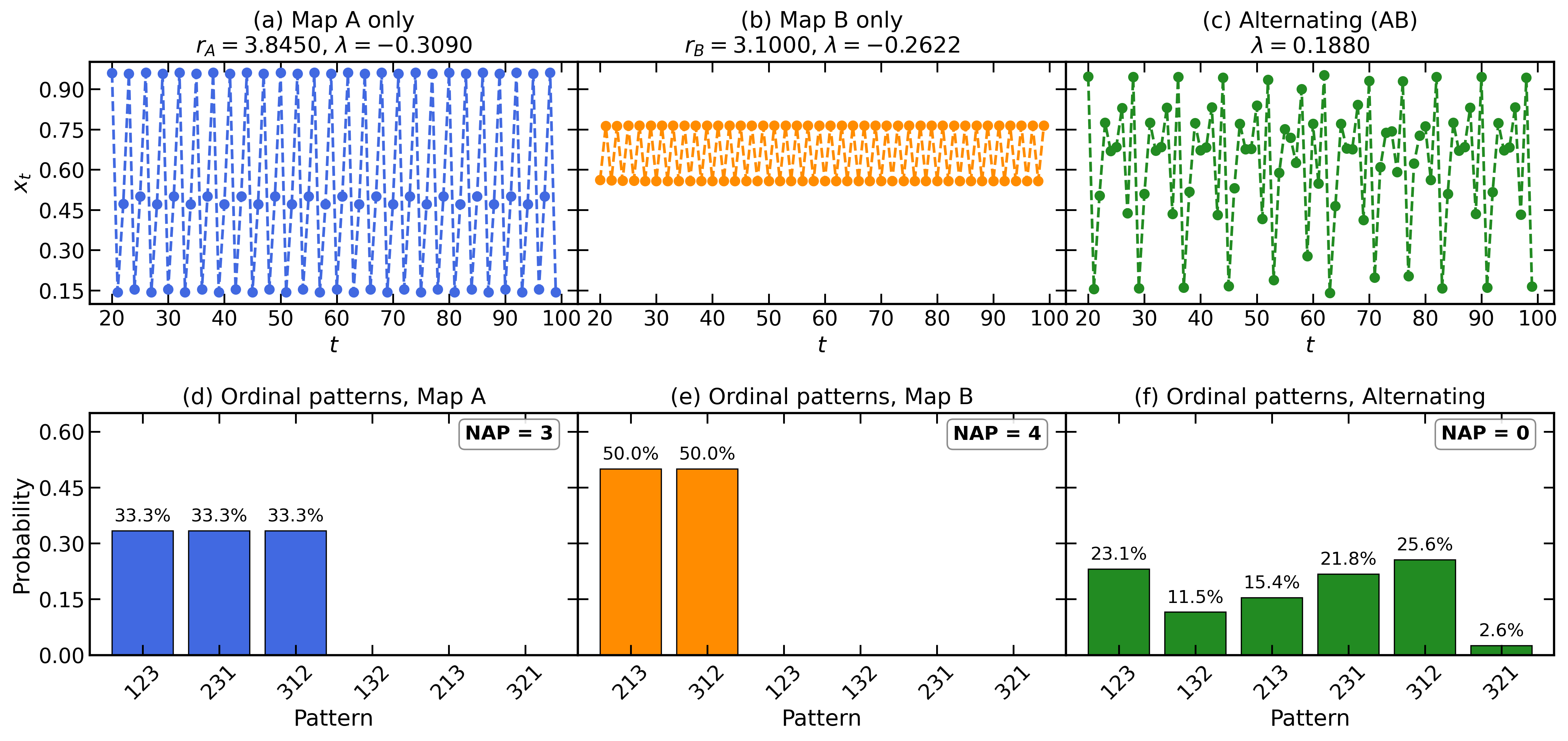}
    \caption{Time series (a, b, c) and their resulting ordinal pattern distributions (d, e, f).}
    \label{fig:timeseries_barplot}
\end{figure*}

\begin{figure*}[!htb]
    \centering
    \includegraphics[width=0.79\linewidth]{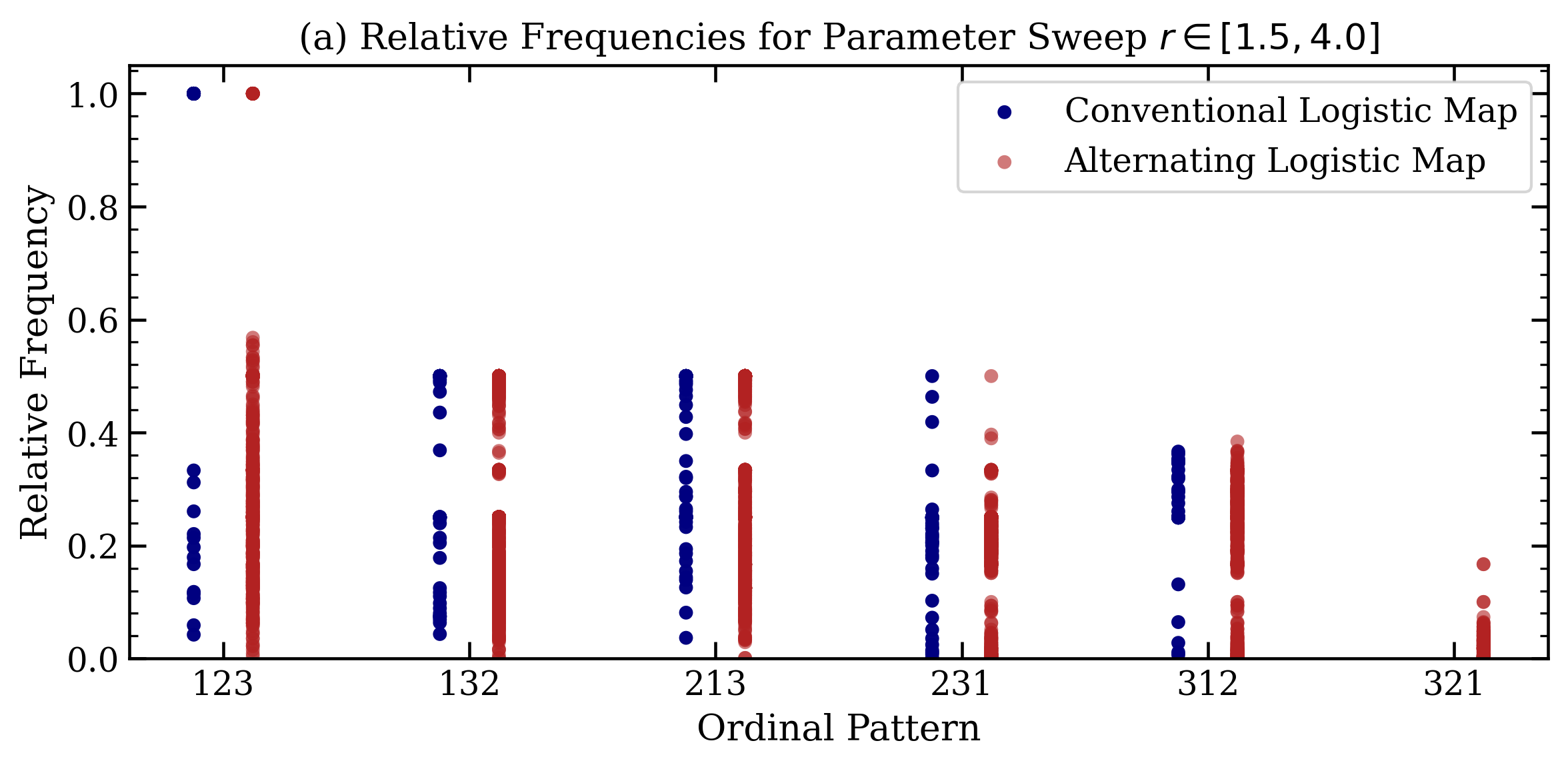}
    \caption{Distribution of ordinal pattern relative frequencies across the parameter space $r \in [1.5, 4.0]$. Scatter points depict observed nonzero frequencies for all six permutation patterns of length $d=3$ evaluated for conventional (blue) and alternating (red) logistic maps.}
    \label{fig:relfreqpatterns}
\end{figure*}

\begin{figure*}[!htb]
    \centering
    \includegraphics[width=0.99\linewidth]{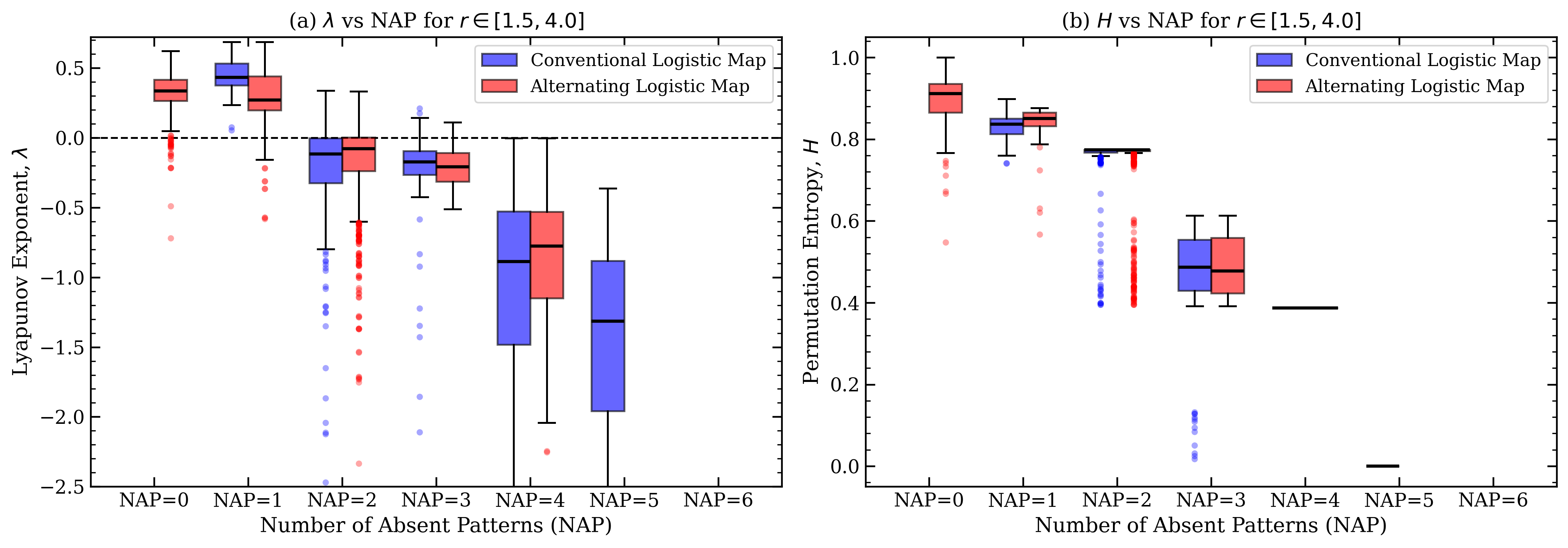}
    \caption{Boxplots showing the relationship between the number of absent patterns (NAP) and dynamical quantifiers for conventional and alternating logistic maps. (a) Lyapunov exponent $\lambda$ vs NAP; (b) permutation entropy $H$ vs NAP.}
    \label{fig:lyapunov_vs_entropy_NPA}
\end{figure*}

\begin{figure}[!htb]
    \centering
    \includegraphics[width=0.99\linewidth]{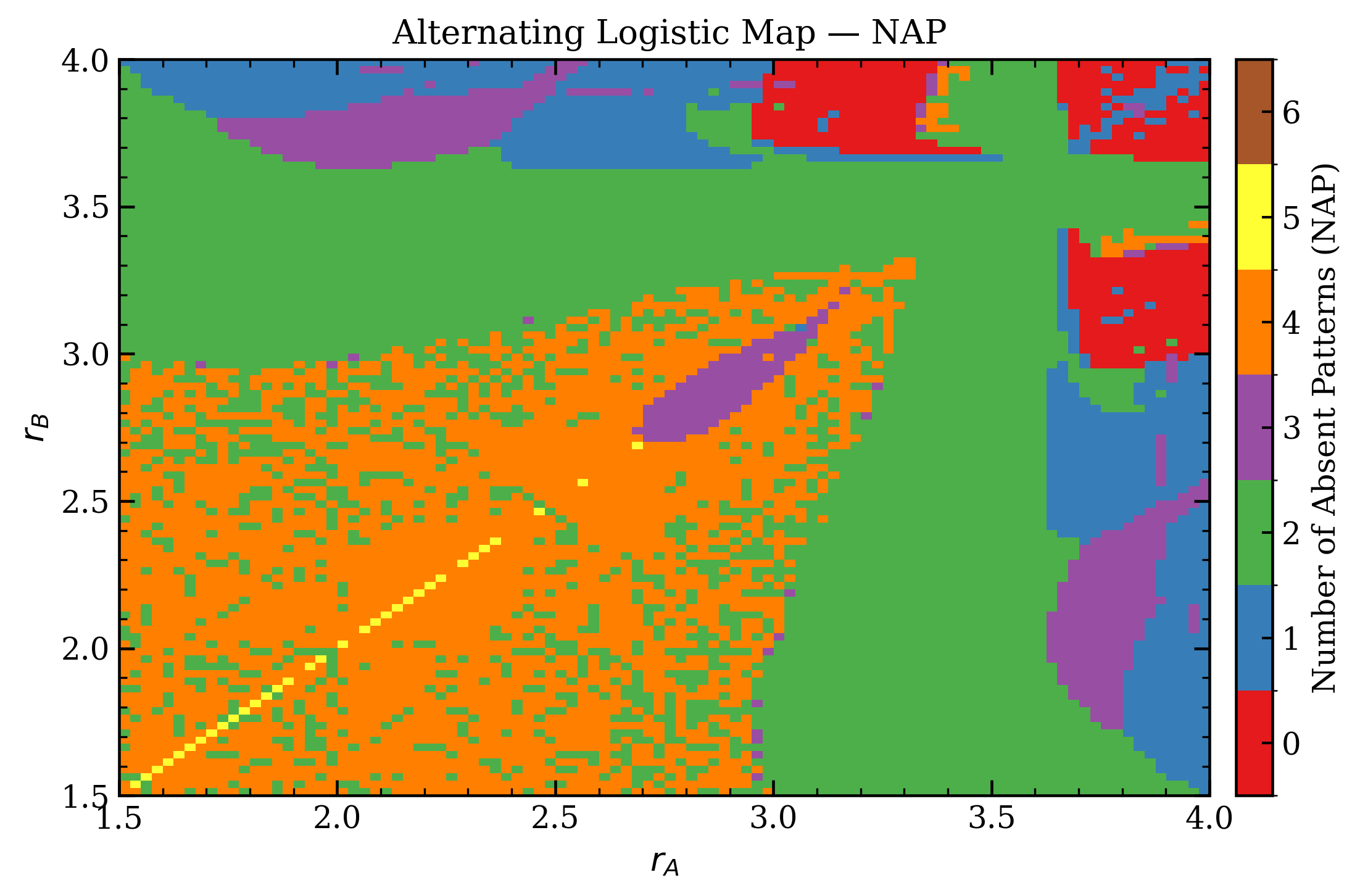}
    \caption{Heatmap of the number of absent patterns (NAP) in the control parameter space $(r_A, r_B)$ for the alternating logistic map system. The ordinal permutation spectrum for block size $d=3$ is computed from transient-free time series across $r_A, r_B \in [1.5, 4.0]$.}
    \label{fig:heatmapNPA}
\end{figure}

Throughout this section, we present simulations, and in~\ref{app:exact} we present a formal proof that corroborates our findings. Additional results are provided in~\ref{app:geometric} and ~\ref{app:robustness}.

Figure~\ref{fig:bifdiag} shows that the onset of chaos shifts relative to the reference value of the conventional logistic map, $r \approx 3.5699$ (the accumulation point), but the Feigenbaum-like~\cite{feigenbaum1978quantitative} scenario (a cascade of bifurcations to chaos) is not destroyed by the switching process (panels a and b). After chaos has set in, we still observe that the Lyapunov exponent frequently alternates between positive and negative values as $r_A$ varies, with extended chaotic regimes interspersed with stable windows where $\lambda$ drops below zero (panels c and d). This robust nonmonotonic behavior across different parameter ranges indicates that reducing the secondary parameter $r_B$, interpreted as a fixed seasonal regime, acts as a dissipative barrier that limits the expansion of chaotic trajectories in the alternating logistic map. Consequently, the intensity of this seasonal regime plays a key role in determining whether chaos emerges or is suppressed.

Figure~\ref{fig:timeseries_barplot} illustrates that for isolated Map A (panels a, d), a period-3 cycle restricts the ordinal distribution to three equiprobable patterns ($\sim 33.33\%$ each), resulting in $\text{NAP} = 3$. 
By contrast, isolated Map B (panels b, e) exhibits a period-2 cycle constrained to two patterns ($50.0\%$ each), yielding $\text{NAP} = 4$.
Under alternating dynamics (panels c, f), we see that pattern $321$, which is forbidden in both individual maps, appears with a probability of $2.6\%$. This contrasts with the conventional logistic map, for which it has been shown that $\text{NAP} \geq 1$ in the chaotic regime. Notably, the time series yield $\lambda_A < 0$, $\lambda_B < 0$, but $\lambda_{AB} > 0$, implying the order + order $\rightarrow$ chaos variant of the Parrondo paradox~\cite{pires2026chaos}.

Figure~\ref{fig:relfreqpatterns} provides a   statistical analysis across the parameter interval $r \in [1.5, 4.0]$. The scatterplot depicts observed frequencies for all six permutation patterns of length $d=3$, with each point representing the relative frequency of a specific ordinal pattern at a given parameter value for a given time series. We clearly see that the emergence of the novel pattern $321$ is not restricted to specific parameter choices but is instead a robust effect.

Figure~\ref{fig:lyapunov_vs_entropy_NPA} synthesizes the relationship between the ordinal pattern structure and two fundamental dynamical quantifiers—the Lyapunov exponent $\lambda$ and the permutation entropy $H$—by mapping them against the number of absent patterns (NAP). Panel (a) shows an overall inverse correlation for both conventional and alternating logistic maps: as the Lyapunov exponent increases toward positive values (indicating chaos), the NAP generally decreases. Conversely, stable regions ($\lambda < 0$) correspond to higher NAP values, reflecting the reduced diversity of ordinal patterns in regular dynamics. To explain this relationship, note that chaos promotes broader exploration of the ordinal pattern space, thereby minimizing the number of absent patterns. Panel (b) clarifies the relationship between permutation entropy $H$ and NAP. Again, for both the conventional and alternating maps, a robust inverse relationship is observed: higher entropy corresponds to lower NAP.  

Figure~\ref{fig:heatmapNPA} provides a   two-parameter heatmap across the control space $(r_A, r_B)$. The diagonal line $r_A = r_B$ recovers the autonomous conventional logistic map. Departing from this diagonal into the nonautonomous domain ($r_A \neq r_B$) unveils a sophisticated nonmonotonic landscape for NAP. We observe that the new effect we have identified—the emergence of all patterns ($\text{NAP} = 0$, red points)—is associated with parameter regions that favor high values of both $r_A$ and $r_B$. This can be understood by noting that these regions tend to favor chaos.

\section{Discussion}
\label{sec:disc}

\subsection{Mechanism}

Our main result is the counterintuitive reactivation of forbidden patterns in alternating maps. As demonstrated in  ~\ref{app:exact}, this phenomenon can be rigorously proven by establishing that a fundamental condition for the realization of the $321$ ordinal pattern ($x_t > x_{t+1} > x_{t+2}$) is 
\begin{align}\label{eq:proof_fourth}
1-\frac{1}{r_B}  &< x_{t+1} < 1-\frac{1}{r_A}.
\end{align}
Consequently, for the autonomous logistic map ($r_A = r_B$), the intermediate bounds of Eq.~\eqref{eq:proof_fourth} collapse into a null set, rendering the $321$ pattern strictly forbidden. 
Conversely, the condition $r_A > r_B$ yields valid solutions for Eq.~\eqref{eq:proof_fourth}, actively opening a finite window in phase space that accommodates the previously forbidden pattern.
In agreement with Refs.~\cite{amigo2013switching,amigo2013entropy}, we demonstrate that parameter switching significantly impacts the entropy of the composite maps. Apart from that, we extend this understanding by showing that the overall entropy increase is tied to the reactivation of forbidden patterns.

\textcolor{black}{
Note that forbidden-pattern reactivation is not a finite-time numerical artifact, as it is established analytically in Appendix A and geometrically in Appendix B. Besides that, note in Appendix C that our main finding is not specific to quadratic maps. }

\subsection{Shrimp-like structures}
A closer look at the two-parameter phase space in Fig.~\ref{fig:heatmapNPA} reveals a striking topological feature: the nonautonomous domain ($r_A \neq r_B$) is organized into intricate structures embedded within the chaotic matrix. Notably, these geometries display the characteristic morphological signatures of the so-called shrimp-like complex structures  introduced by Jason Gallas~\cite{gallas1993structure, gallas1993dissecting}. 
While shrimp structures are well-documented phenomena~\cite{gallas1993structure,gallas1993dissecting,bonatto2007periodicity,stoop2010shrimps,beims2025sand}, here we discover a new manifestation in the parameter space of NAP.

\subsection{Informational Framework}

To shed further light on this phenomenon from an informational perspective, we draw a parallel with a Parrondian stochastic model. In that context, two reversible Markovian matrices, $D$ and $U$, which individually satisfy detailed balance with zero microscopic entropy production, are alternated with probability $\gamma$. This yields a composite matrix $M (\gamma) = (1 - \gamma) \, D + \gamma \, U$ that breaks detailed balance (further details in~\cite{lee2003minimal}).
This mixture breaks detailed balance due to the logarithmic nonlinearity of the effective transition probabilities, yielding a nonzero affinity, $\mathcal{A}$. This forces a continuous, positive entropy production rate $\dot{S} = I(\gamma) \times \mathcal{A}(\gamma) > 0$, driving a probability current $I(\gamma)$ that dissipates the injected informational potential~\cite{parrondianMarkovChains2026}.

In the present composite system $F_{r_A,r_B}$, parameter alternation operates analogously. The alternating protocol acts as an external drive that injects Kolmogorov-Sinai (KS) metric entropy into the system ($h_{KS} = \lambda_{AB} > 0$). This lifts periodic phase-space trapping and deforms the one-dimensional phase-space manifold, bypassing the geometric prohibitions that prevent the $321$ pattern in autonomous maps.

Conversely, for the inverse Parrondo paradox, the alternating protocol acts as an active entropy sink. In the individual maps, positive KS entropy production ($h_{KS} = \lambda > 0$) reflects continuous information generation. Upon combining the two maps, the switching mechanism extracts metric entropy from the system: $h_{KS}^{AB} = \max(0, \lambda_{AB}) = 0.$ 
This time-dependent driving dissipates internal dynamical uncertainty, collapsing the continuous state space onto a periodic attractor.

\subsection{Potential experimental implementation}

The phenomena predicted here are within reach of existing experimental platforms. 
The logistic map and closely related one-dimensional maps have already been implemented electronically, with experiments in agreement with the corresponding theoretical dynamics~\cite{suneel2006electronic,campos2009simple,garcia2013difference}. More elaborate electronic implementations have also realized coupled~\cite{l2016electronically,mhiri2019experimental} and networked~\cite{gutierrez2025non} logistic maps.

\section{Final remarks}\label{sec:finalremarks}

We report the first systematic application of Bandt-Pompe ordinal methodology to Parrondian chaotic maps. Our findings show that time-dependent parameter switching is far more than a simple superposition of isolated maps. Nonautonomous composite protocols act as an active non-equilibrium driving mechanism that fundamentally reshapes the combinatorial landscape of a time series. In this way, temporal switching embeds the system within a higher-dimensional parameter space, which directly clarifies how nonautonomous driving breaks conventional topological constraints to expand the space of admissible patterns.

While we have focused on dynamical systems that undergo a gradual period-doubling route to chaos, future work should investigate how the ordinal landscape of Parrondian chaotic maps adapts under different routes to chaos. This could be addressed by employing recently proposed generalized logistic maps~\cite{pires2025composing}, which are capable of exhibiting both gradual and abrupt transitions to chaos.
\textcolor{black}{Another worthwhile avenue of research would be to evaluate the forbidden and reactivated patterns in  hyperchaotic systems~\cite{lai2023design,lai2024two,rossler1979equation}, exploring connections with Parrondo's Paradox and its inverse. }

\section*{Acknowledgments}
The authors thank CNPq for financial support. 
M.S.S. and G.H.U.S. acknowledge fellowships from CAPES. 
E.P.P. acknowledges support from FAPEAP. 
S.M.D.Q. acknowledges support from FAPERJ.

\color{black}

\appendix

\section{Proof of the Mechanism}
\label{app:exact}

\begin{proposition}
\label{theo:main}
Let $f_r(x)=r \, x \, (1-x)$ with $r_A>2$, $r_B>2$, and consider the sequence generated by the periodic two-step protocol $x_{t+1}=f_{r_A}(x_t)$ for even $t$ and $x_{t+1}=f_{r_B}(x_t)$ for odd $t$. For an embedding dimension $d=3$, the purely decreasing ordinal pattern $321$ ($x_t > x_{t+1} > x_{t+2}$) starting at an even step $t$ is mathematically permitted if $r_A > r_B$ (the nonautonomous case), whereas it remains strictly forbidden if $r_A = r_B$ (the autonomous case). Furthermore, for any higher embedding dimension $d \ge 4$, the monotonically decreasing ordinal pattern $d(d-1)\dots 21$ ($x_t > x_{t+1} > \dots > x_{t+d-1}$) remains strictly forbidden for any fixed parameter choice under two-step alternation.
\end{proposition}

\begin{proof}
For the sake of simplicity, let us assume $r_A>2$ and $r_B>2$, which ensures that the logistic decreasing-branch thresholds reside strictly inside $(0,1)$

\begin{align}
0 &< 1-\frac{1}{r_A} \equiv w_A < 1, \\ 
0 &< 1-\frac{1}{r_B} \equiv w_B < 1.
\end{align}
Since $w_A, w_B > 1/2$, both maps $f_{r_A}$ and $f_{r_B}$ operate strictly on their decreasing branches on $[w_A, 1]$ and $[w_B, 1]$, respectively.

We evaluate the progression steps starting at an even step $t$:
\begin{align}
x_{t+1} &= f_{r_A}(x_t), \\
x_{t+2} &= f_{r_B}(x_{t+1}), \\
x_{t+3} &= f_{r_A}(x_{t+2}), 
\end{align}
and so forth by induction.

\paragraph{Case 1: Dimension $d=3$ (Pattern $321$)}
To satisfy the first segment $x_t > x_{t+1}$, the inequality $x_t > r_A x_t (1-x_t)$ forces a lower bound on the initial state
\begin{equation}
x_t > 1-\frac{1}{r_A} = w_A.
\end{equation}

Because $f_{r_A}$ is strictly decreasing on $[w_A, 1]$, the maximum possible value of $x_{t+1}$ is bounded by evaluating $f_{r_A}$ at the lower boundary $w_A$
\begin{equation}
x_{t+1} < f_{r_A}(w_A) = w_A.
\label{eq:2nd_step} 
\end{equation}

The second sequential segment demands $x_{t+1} > x_{t+2}$, yielding $x_{t+1} > r_B x_{t+1} (1-x_{t+1})$, which imposes a minimum bound on the intermediate state
\begin{equation}
x_{t+1} > 1-\frac{1}{r_B} = w_B.
\label{eq:3rd_step} 
\end{equation}

Consolidating Eqs.~(~\ref{eq:2nd_step})~and~(~\ref{eq:3rd_step}), the intermediate state must be confined within the continuous phase-space window:
\begin{equation}
w_B < x_{t+1} < w_A.
\label{eq:4th_step} 
\end{equation}

This interval is non-empty solely when $w_A > w_B$. The distance between these two thresholds is
\begin{equation}
w_A - w_B = \left(1-\frac{1}{r_A}\right) - \left(1-\frac{1}{r_B}\right) = \frac{r_A - r_B}{r_A r_B}.
\end{equation}

Consequently, $w_A > w_B$ equates exactly to $r_A > r_B$, validating the nonautonomous reactivation mechanism for $d=3$. For any autonomous configuration ($r_A = r_B = r$), $w_A = w_B$, collapsing the window into a null set and rendering pattern $321$ forbidden.

\paragraph{Case 2: Arbitrary Dimension $d \ge 4$.}

Extending the sequence to $d=4$ requires the additional inequality $x_{t+2} > x_{t+3} = f_{r_A}(x_{t+2})$ which demands
\begin{align}
x_{t+2} &> 1-\frac{1}{r_A} = w_A.
\label{eq:5th_step} 
\end{align}

Simultaneously, since $x_{t+1} \in (w_B, w_A)$ specifically lies on the decreasing branch of $f_{r_B}$ (as $w_B > 1/2$), the upper bound of $x_{t+2} = f_{r_B}(x_{t+1})$ is obtained by evaluating $f_{r_B}$ at the lower bound $x_{t+1} \to w_B^+$
\begin{equation}
x_{t+2} < f_{r_B}(w_B) = w_B.
\label{eq:6th_step} 
\end{equation}

Combining Eqs.~(~\ref{eq:5th_step}) and~(~\ref{eq:6th_step}) confines $x_{t+2}$ to the window
\begin{equation}
w_A < x_{t+2} < w_B.
\end{equation}

For this second window to be non-empty, we must have $w_B > w_A$, which requires $r_B > r_A$.

By induction, for any embedding dimension $d \ge 3$, realizing the monotonically decreasing pattern $x_t > x_{t+1} > \dots > x_{t+d-1}$ under periodic alternation requires all intermediate states $x_{t+k}$ ($1 \le k \le d-2$) to satisfy alternating boundary windows $W_k$
\begin{equation}
W_k = \begin{cases} 
w_B < x_{t+k} < w_A, & \text{for } k \text{ odd } (\implies r_A > r_B), \\
w_A < x_{t+k} < w_B, & \text{for } k \text{ even } (\implies r_B > r_A).
\end{cases}
\end{equation}

For $d=3$, only $k=1$ exists, so $r_A > r_B$ suffices to open $W_1$. However, for any $d \ge 4$, both $k=1$ and $k=2$ must be simultaneously satisfied along the same trajectory, imposing the mutually exclusive conditions $r_A > r_B$ and $r_B > r_A$. Thus, under a two-step alternation, strictly decreasing patterns of length $d \ge 4$ remain topologically forbidden for all parameter pairs $(r_A, r_B)$. 

\end{proof}

\begin{corollary}[Parameter Exchange Symmetry for $r_A < r_B$]\label{cor:symmetry}
The reactivation criterion for $d=3$ is invariant under parameter exchange $(r_A \leftrightarrow r_B)$, provided $r_A \neq r_B$. Specifically, when $r_A < r_B$, pattern $321$ is reactivated along trajectories initiated at odd time steps $t^\prime = t+1$.
\end{corollary}

\begin{proof}
By discrete time-translation invariance of the alternating dynamics, shifting the initial observation step from an even index $t$ to an odd index $t^\prime = t+1$ transforms the composite mapping sequence from $f_{r_B} \circ f_{r_A}$ to $f_{r_A} \circ f_{r_B}$. Relabelling $(r_A, r_B) \mapsto (r_B, r_A)$ in Proposition~\ref{theo:main} directly yields the non-empty phase-space window $w_A < x_{t^\prime + 1} < w_B$ with width $w_B - w_A = (r_B - r_A)/(r_A r_B) > 0$.
Consequently, the empirical probability $p(321)$ over the full time series remains strictly positive for both $r_A > r_B$ and $r_A < r_B$.
\end{proof}

\section{Geometric perspective}
\label{app:geometric}

\begin{figure*}[!htb]
\centering
\includegraphics[width=0.89\linewidth]{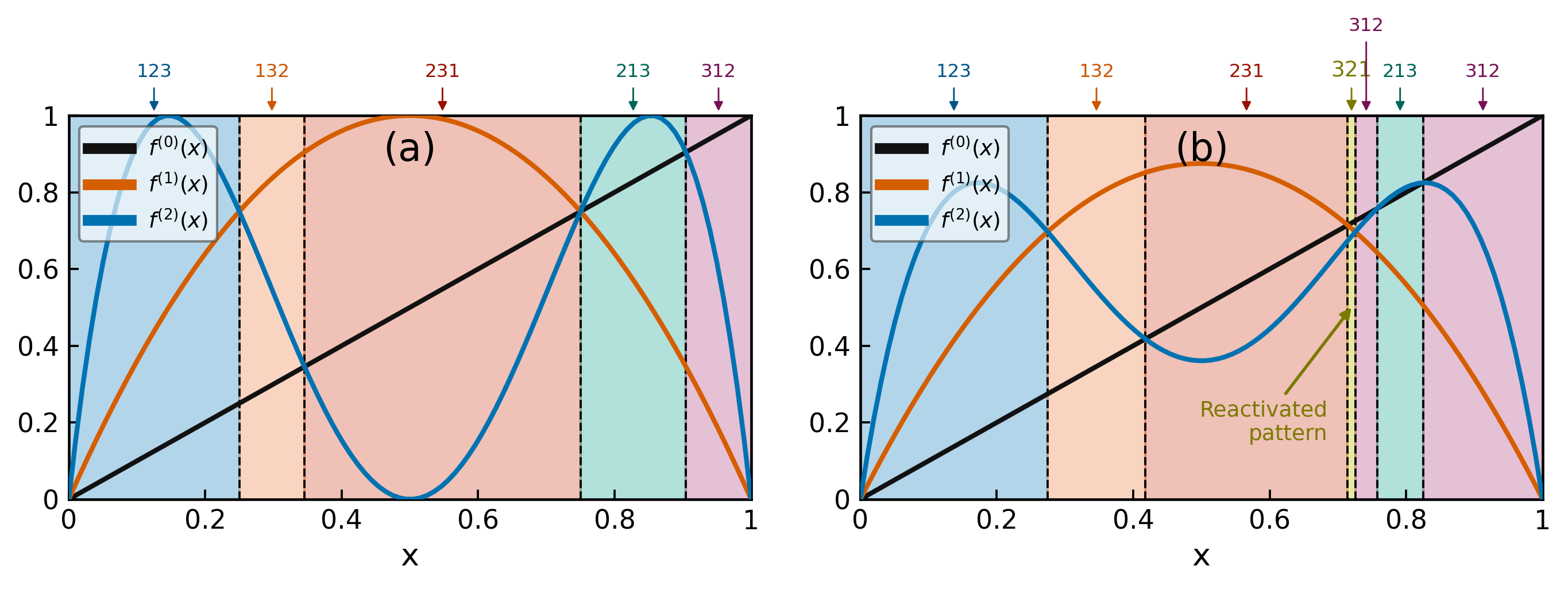}
\caption{
\textcolor{black}{
Ordinal partition of the unit interval induced by the conventional and alternating logistic
maps. }
}
\label{fig:reactived}
\end{figure*}

Figure~\ref{fig:reactived} reveals that from a geometric picture, the 
reactivation of a forbidden pattern  corresponds to the \emph{birth of a
finite interval in state space associated with the curves $f^{(n)}(x)$} where \begin{align}
f^{(0)}(x) &= x, \label{eq:geom_f0}\\
f^{(1)}(x) &= f_{r_A}(x) = r_A x(1-x), \label{eq:geom_f1}\\
f^{(2)}(x) &= f_{r_B}\!\left(f^{(1)}(x)\right)
= r_B f^{(1)}(x)\bigl(1 - f^{(1)}(x)\bigr), \label{eq:geom_f2}
\end{align}

\section{Robustness}
\label{app:robustness}

\begin{figure*}[!htb]
    \centering    \includegraphics[width=0.99\linewidth]{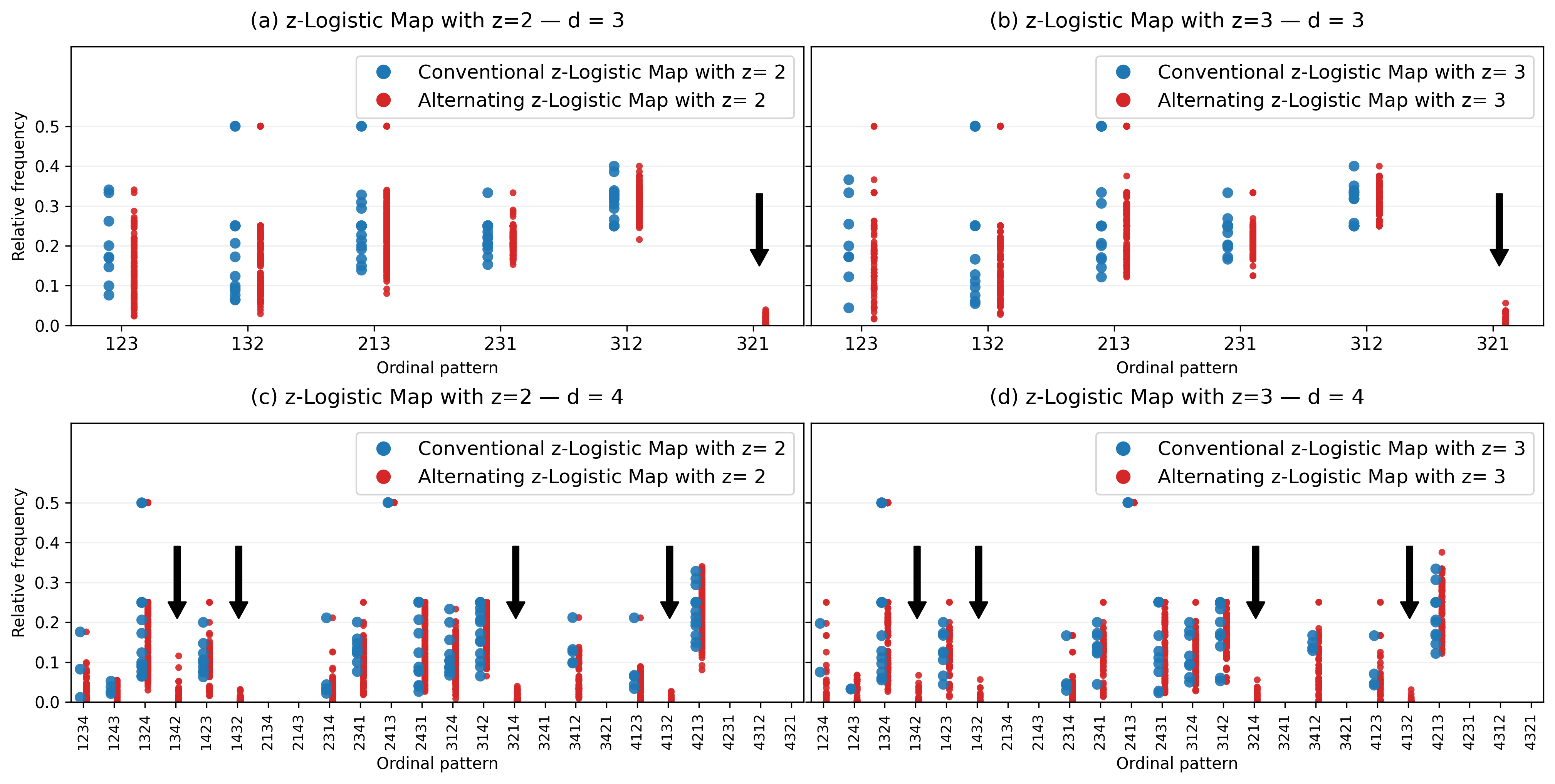}
    \caption{
    \textcolor{black}{ Distribution of ordinal pattern relative frequencies across the parameter space \(r \in [1.0, 2.0]\) for the \(z\)-logistic map. Scatter points depict observed nonzero frequencies for permutation patterns of length \(d=3\) (top row) and \(d=4\) (bottom row) evaluated for conventional (blue) and alternating (red) \(z\)-logistic maps. } }
\label{fig:relfreqpatterns_zlogistic}
\end{figure*}

Figure~\ref{fig:relfreqpatterns_zlogistic} shows that our results from the main letter are also valid for maps different from the 
standard 
logistic map, such as \(z\)-logistic maps $x_{t+1} = 1 - r|x_t|^z$ (with \(z \in \{2, 3\}\)) and distinct block-sizes (\(d=3\) and \(d=4\)). 
The black arrows highlight the reactivated patterns (e.g., `321` for \(d=3\), and `1342`, `1432`, `3214`, `4132` for \(d=4\)). That is, these findings confirm  that the mechanism driving ordinal pattern reactivation is robust to changes in the nonlinearity parameter \(z\) and holds for higher embedding dimensions.

\color{black} 

\small
\bibliographystyle{elsarticle-num}
\bibliography{refs.bib}

@PREAMBLE{
 "\providecommand{\noopsort}[1]{}" 
 # "\providecommand{\singleletter}[1]{#1}%" 
}

@article{voltarelli2026interpretable,
  title={Interpretable liquid crystal phase classification via two-by-two ordinal patterns},
  author={Voltarelli, Leonardo GJM and Osiecka-Drewniak, Natalia and Piwowarczyk, Marcin and Juszy{\'n}ska-Ga{\l}{\k{a}}zka, Ewa and Zola, Rafael S and Perc, Matja{\v{z}} and Ribeiro, Haroldo V},
  journal={Physical Review E},
  volume={113},
  number={4},
  pages={045414},
  year={2026},
  publisher={APS}
}

@article{fuentealba2025permutation,
  title={Permutation entropy for the characterization of the attractive Hamiltonian mean-field model},
  author={Fuentealba, Melissa G and Rivera, Danilo M and Navarro, Roberto E},
  journal={Physical Review E},
  volume={111},
  number={6},
  pages={064205},
  year={2025},
  publisher={APS}
}

@article{gallas1993structure,
  title     = {Structure of the parameter space of the H{\'e}non map},
  author    = {Gallas, Jason A. C.},
  journal   = {Physical Review Letters},
  volume    = {70},
  number    = {18},
  pages     = {2714--2717},
  year      = {1993},
  publisher = {APS}
}

@article{gallas1993dissecting,
  title     = {Dissecting shrimps: results for some one-dimensional physical models},
  author    = {Gallas, Jason A. C.},
  journal   = {Physica A: Statistical Mechanics and its Applications},
  volume    = {202},
  number    = {1--2},
  pages     = {196--223},
  year      = {1994},
  publisher = {Elsevier}
}

@article{bonatto2007periodicity,
  title     = {Periodicity hub and spiral structure in the parameter space of an optically injected semiconductor laser},
  author    = {Bonatto, Cristian and Gallas, Jason A. C.},
  journal   = {Physical Review E},
  volume    = {75},
  number    = {5},
  pages     = {055204},
  year      = {2007},
  publisher = {APS}
}

@article{stoop2010shrimps,
  title     = {Shrimps: Occurrence, scaling and relevance},
  author    = {Stoop, Ruedi and Uwate, Yoko and Stoop, R. L.},
  journal   = {International Journal of Bifurcation and Chaos},
  volume    = {22},
  number    = {10},
  pages     = {1250239},
  year      = {2012},
  publisher = {World Scientific}
}

@article{mihailovic2025permutation,
  title={Permutation Entropy and Its Niche in Hydrology: A Review},
  author={Mihailovi{\'c}, Dragutin T},
  journal={Entropy},
  volume={27},
  number={6},
  pages={598},
  year={2025},
  publisher={MDPI}
}

@Article{amigo2006order,
  title		= {Order patterns and chaos},
  author	= {José M. Amigó and Ljupco Kocarev and Janusz Szczepanski},
  journal	= {Physics Letters A},
  volume	= {355},
  number	= {1},
  pages		= {27--31},
  year		= {2006}
}

@Article{amigo2007true,
  title		= {True and false forbidden patterns in deterministic and random dynamics},
  author	= {Jos{\'e} Mar{\'\i}a Amig{\'o} and Samuel Zambrano and Miguel AF Sanju{\'a}n},
  journal	= {EPL (Europhysics Letters)},
  volume	= {79},
  number	= {5},
  pages		= {50001},
  year		= {2007}
}

@Article{bandt2002permutation,
  title		= {Permutation Entropy: {A} Natural Complexity Measure for Time Series},
  volume	= {88},
  pages		= {174102},
  journal	= {Physical Review Letters},
  author	= {Christoph Bandt and Bernd Pompe},
  year		= {2002}
}

@Article{riedl2013practical,
  author	= {M. Riedl and A. Müller and N. Wessel},
  year		= {2013},
  title		= {Practical considerations of permutation entropy},
  journal	= {The European Physical Journal Special Topics},
  pages		= {249--262},
  volume	= {222},
  issue		= {2}
}

@article{pessa2021ordpy,
  title={ordpy: A Python package for data analysis with permutation entropy and ordinal network methods},
  author={Pessa, Arthur AB and Ribeiro, Haroldo V},
  journal={Chaos: An Interdisciplinary Journal of Nonlinear Science},
  volume={31},
  number={6},
  year={2021},
  publisher={AIP Publishing} 
}

@Article{zunino2009forbidden,
  title		= {Forbidden patterns, permutation entropy and stock market inefficiency},
  journal	= {Physica A},
  volume	= {388},
  number	= {14},
  pages		= {2854--2864},
  year		= {2009},
  author	= {Luciano Zunino and Massimiliano Zanin and Benjamin M. Tabak and Darío G. Pérez and Osvaldo A. Rosso}
}

@article{shu2024estimating,
  title={Estimating the predictability limit of meteorological variables using permutation entropy},
  author={Shu, ZR and Deng, HC and Chan, PW and Yan, L},
  journal={Physics of Fluids},
  volume={36},
  number={11},
  year={2024},
  publisher={AIP Publishing}
}

@article{gancio2024permutation,
  title={Permutation entropy analysis of EEG signals for distinguishing eyes-open and eyes-closed brain states: Comparison of different approaches},
  author={Gancio, Juan and Masoller, Cristina and Tirabassi, Giulio},
  journal={Chaos: An Interdisciplinary Journal of Nonlinear Science},
  volume={34},
  number={4},
  year={2024},
  publisher={AIP Publishing}
}

@article{suriano2025information,
  title={Information Theory Quantifiers in Cryptocurrency Time Series Analysis},
  author={Suriano, Micaela and Caram, Leonidas Facundo and Caiafa, Cesar and Merlino, Hern{\'a}n Daniel and Rosso, Osvaldo Anibal},
  journal={Entropy},
  volume={27},
  number={4},
  pages={450},
  year={2025},
  publisher={MDPI}
}

@article{abram2025atom,
  title={Atom’s Dynamics and Crystal Structure: An Ordinal Pattern Method},
  author={Abram, Rafa{\l} and Nowak, Roman and Chrobak, Dariusz},
  journal={The Journal of Physical Chemistry A},
  volume={129},
  number={4},
  pages={1136--1142},
  year={2025},
  publisher={ACS Publications}
}

@article{fernandes2021predictability,
  title={Predictability of COVID-19 worldwide lethality using permutation-information theory quantifiers},
  author={Fernandes, Leonardo HS and Araujo, Fernando HA and Silva, Maria AR and Acioli-Santos, Bartolomeu},
  journal={Results in Physics},
  volume={26},
  pages={104306},
  year={2021},
  publisher={Elsevier}
}

@article{gancio2025identifying,
  title={Identifying and anticipating the threshold bifurcation of a complex laser with permutation entropy},
  author={Gancio, Juan and Masoller, Cristina and Marconi, Mathias},
  journal={Physical Review Letters},
  volume={135},
  number={9},
  pages={093802},
  year={2025},
  publisher={APS}
}

@article{pinto2025cryptocurrency,
  title={Cryptocurrency time series on the Binary Complexity-Entropy Plane: Ranking efficiency from the perspective of complex systems},
  author={Pinto, Erveton P and Pires, Marcelo A and da Silva, Rone N and Queir{\'o}s, S{\'\i}lvio M Duarte},
  journal={Physica A: Statistical Mechanics and its Applications},
  pages={130699},
  year={2025},
  publisher={Elsevier}
}

@article{pires2026chaos,
  title={Chaos and Parrondo’s paradox: an overview},
  author={Pires, Marcelo A and Pinto, Erveton P and C{\'a}novas, Jose S and Queir{\'o}s, Silvio M Duarte},
  journal={The European Physical Journal Special Topics},
  pages={1--29},
  year={2026},
  publisher={Springer}
}

@article{harmer1999losing,
  title={Losing strategies can win by Parrondo's paradox},
  author={Harmer, Gregory P and Abbott, Derek},
  journal={Nature},
  volume={402},
  number={6764},
  pages={864--864},
  year={1999},
  publisher={Nature Publishing Group UK London}
}

@article{bucolo2002does,
  title={Does chaos work better than noise?},
  author={Bucolo, Maide and Caponetto, Riccardo and Fortuna, Luigi and Frasca, Mattia and Rizzo, Alessandro},
  journal={IEEE Circuits and Systems Magazine},
  volume={2},
  number={3},
  pages={4--19},
  year={2002},
  publisher={IEEE}
}

@article{kocarev2002lyapunov,
  title={Lyapunov exponents, noise-induced synchronization, and Parrondo’s paradox},
  author={Kocarev, Ljupco and Tasev, Zarko},
  journal={Physical Review E},
  volume={65},
  number={4},
  pages={046215},
  year={2002},
  publisher={APS}
}

@article{almeida2005can,
  title={Can two chaotic systems give rise to order?},
  author={Almeida, J. and Peralta-Salas, D. and Romera, M.},
  journal={Physica D: Nonlinear Phenomena},
  volume={200},
  number={1-2},
  pages={124--132},
  year={2005},
  publisher={Elsevier}
}

@article{boyarsky2005randomly,
  title={Randomly chosen chaotic maps can give rise to nearly ordered behavior},
  author={Boyarsky, Abraham and G{\'o}ra, Pawe{\l} and Islam, Md Shafiqul},
  journal={Physica D: Nonlinear Phenomena},
  volume={210},
  number={3-4},
  pages={284--294},
  year={2005},
  publisher={Elsevier}
}

@article{canovas2013revisiting,
  title={Revisiting Parrondo's paradox for the logistic family},
  author={C\'anovas, Jose S and Mu\~noz, Maria},
  journal={Fluctuation and Noise Letters},
  volume={12},
  number={03},
  pages={1350015},
  year={2013},
  publisher={World Scientific}
}

@article{harmer2002review,
  title={A review of Parrondo's paradox},
  author={Harmer, Gregory P and Abbott, Derek},
  journal={Fluctuation and Noise Letters},
  volume={2},
  number={02},
  pages={R71--R107},
  year={2002},
  publisher={World Scientific}
}

@article{abbott2010asymmetry,
  title={Asymmetry and disorder: A decade of Parrondo's paradox},
  author={Abbott, Derek},
  journal={Fluctuation and Noise Letters},
  volume={9},
  number={01},
  pages={129--156},
  year={2010},
  publisher={World Scientific}
}

@article{lai2020parrondo,
  title={Parrondo’s paradox from classical to quantum: A review},
  author={Lai, Joel Weijia and Cheong, Kang Hao},
  journal={Nonlinear Dynamics},
  volume={100},
  number={1},
  pages={849--861},
  year={2020},
  publisher={Springer}
}

@article{cheong2019paradoxical,
  title={Paradoxical survival: Examining the Parrondo effect across biology},
  author={Cheong, Kang Hao and Koh, Jin Ming and Jones, Michael C},
  journal={BioEssays},
  volume={41},
  number={6},
  pages={1900027},
  year={2019},
  publisher={Wiley Online Library}
}

@article{wen2024parrondo,
  title={Parrondo's paradox reveals counterintuitive wins in biology and decision making in society},
  author={Wen, Tao and Cheong, Kang Hao},
  journal={Physics of Life Reviews},
  volume={51},
  pages={33--59},
  year={2024},
  publisher={Elsevier}
}

@article{ximenes2024parrondo,
  title = {Parrondo's effect in continuous-time quantum walks},
  author = {Ximenes, J. J. and Pires, M. A. and Villas-B\^oas, J. M.},
  journal = {Phys. Rev. A},
  volume = {109},
  issue = {3},
  pages = {032417},
  numpages = {7},
  year = {2024},
  month = {Mar},
  publisher = {American Physical Society}
}

@article{pires2020quantum,
  title = {Quantum walks with sequential aperiodic jumps},
  author = {Pires, M. A. and Queir\'os, S. M. Duarte},
  journal = {Physical Review E},
  volume = {102},
  issue = {1},
  pages = {012104},
  numpages = {15},
  year = {2020},
  month = {Jul},
  publisher = {APS}  
}

@article{platakis2025review,
  title={Review of Recent (2015--2024) Popular Entropy Definitions Applied to Physiological Signals},
  author={Platakis, Dimitrios and Manis, George},
  journal={Entropy},
  volume={27},
  number={9},
  pages={983},
  year={2025}
}

@article{sepulveda2024applications,
  title={Applications of entropy in data analysis and machine learning: a review},
  author={Sep{\'u}lveda-Fontaine, Salom{\'e} A and Amig{\'o}, Jos{\'e} M},
  journal={Entropy},
  volume={26},
  number={12},
  pages={1126},
  year={2024},
  publisher={MDPI}
}

@article{wang2023role,
  title={Role of entropy in fault diagnosis of mechanical equipment: a review},
  author={Wang, Zihan and Sun, Yongjian},
  journal={Engineering Research Express},
  volume={5},
  number={3},
  pages={032004},
  year={2023},
  publisher={IOP Publishing}
}

@article{feigenbaum1978quantitative,
  title={Quantitative universality for a class of nonlinear transformations},
  author={Feigenbaum, Mitchell J},
  journal={Journal of statistical physics},
  volume={19},
  number={1},
  pages={25--52},
  year={1978},
  publisher={Springer}
}

@article{may1976simple,
  title={Simple mathematical models with very complicated dynamics},
  author={May, Robert M},
  journal={Nature},
  volume={261},
  number={5560},
  pages={459--467},
  year={1976},
  publisher={Nature Publishing Group UK London}
}

@article{stumpf2026fifty,
  title={Fifty years of chaos theory in biology},
  author={Stumpf, Michael PH and Laidlaw, Zo{\"e}},
  journal={Nature},
  volume={12},
  pages={150},
  year={2026}
}

@article{munch2022rethinking,
  title={Rethinking the prevalence and relevance of chaos in ecology},
  author={Munch, Stephan B and Rogers, Tanya L and Johnson, Bethany J and Bhat, Uttam and Tsai, Cheng-Han},
  journal={Annual Review of Ecology, Evolution, and Systematics},
  volume={53},
  number={1},
  pages={227--249},
  year={2022},
  publisher={Annual Reviews}
}

@article{rogers2022chaos,
  title={Chaos is not rare in natural ecosystems},
  author={Rogers, Tanya L and Johnson, Bethany J and Munch, Stephan B},
  journal={Nature ecology \& evolution},
  volume={6},
  number={8},
  pages={1105--1111},
  year={2022},
  publisher={Nature Publishing Group UK London}
}

@article{maier2010switching,
  title={Switching induced oscillations in the logistic map},
  author={Maier, Makisha PS and Peacock-L{\'o}pez, Enrique},
  journal={Physics Letters A},
  volume={374},
  number={8},
  pages={1028--1032},
  year={2010},
  publisher={Elsevier}
}

@article{beims2025sand,
  title={From sand to shrimps: A tribute to Professor Jason AC Gallas},
  author={Beims, Marcus W and Lind, Pedro G},
  journal={Chaos: An Interdisciplinary Journal of Nonlinear Science},
  volume={35},
  number={7},
  year={2025},
  publisher={AIP Publishing}
}

@article{amigo2023ordinal,
  title={Ordinal methods: Concepts, applications, new developments, and challenges—In memory of Karsten Keller (1961--2022)},
  author={Amig{\'o}, Jos{\'e} M and Rosso, Osvaldo A},
  journal={Chaos: An Interdisciplinary Journal of Nonlinear Science},
  volume={33},
  number={8},
  year={2023},
  publisher={AIP Publishing}
}

@article{leyva202220,
  title={20 years of ordinal patterns: Perspectives and challenges},
  author={Leyva, Inmaculada and Mart{\'\i}nez, Johann H and Masoller, Cristina and Rosso, Osvaldo A and Zanin, Massimiliano},
  journal={Europhysics Letters},
  volume={138},
  number={3},
  pages={31001},
  year={2022},
  publisher={EDP Sciences, IOP Publishing and Societ{\`a} Italiana di Fisica}
}

@article{amigo2013entropy,
  title={Entropy increase in switching systems},
  author={Amig{\'o}, Jos{\'e} M and Kloeden, Peter E and Gim{\'e}nez, {\'A}ngel},
  journal={Entropy},
  volume={15},
  number={6},
  pages={2363--2383},
  year={2013},
  publisher={MDPI}
}

@article{amigo2013switching,
  title={Switching systems and entropy},
  author={Amigo, Jose M and Kloeden, Peter E and Gimenez, Angel},
  journal={Journal of Difference Equations and Applications},
  volume={19},
  number={11},
  pages={1872--1888},
  year={2013},
  publisher={Taylor \& Francis}
}

@article{leo2026ordinal,
  title={Ordinal patterns for characterization of transition to extreme events},
  author={Leo Kingston, S and Kapitaniak, Tomasz and Kathpalia, Aditi},
  journal={Chaos: An Interdisciplinary Journal of Nonlinear Science},
  volume={36},
  number={5},
  year={2026},
  publisher={AIP Publishing}
}

@article{das2024complexity,
  title={Complexity measure of extreme events},
  author={Das, Dhiman and Ray, Arnob and Hens, Chittaranjan and Ghosh, Dibakar and Hassan, Md Kamrul and Dabrowski, Artur and Kapitaniak, Tomasz and Dana, Syamal K},
  journal={Chaos: An Interdisciplinary Journal of Nonlinear Science},
  volume={34},
  number={12},
  year={2024},
  publisher={AIP Publishing}
}

@article{pires2025composing,
  title = {Composing $\ensuremath{\alpha}$-Gauss and logistic maps: Gradual and sudden transitions to chaos},
  author = {Pires, Marcelo A. and Tsallis, Constantino and Curado, Evaldo M. F.},
  journal = {Phys. Rev. E},
  volume = {112},
  issue = {3},
  pages = {034209},
  numpages = {11},
  year = {2025},
  month = {Sep},
  publisher = {American Physical Society}
}

@article{suneel2006electronic,
  title={Electronic circuit realization of the logistic map},
  author={Suneel, Madhekar},
  journal={Sadhana},
  volume={31},
  number={1},
  pages={69--78},
  year={2006},
  publisher={Springer}
}

@article{campos2009simple,
  title={A simple electronic circuit realization of the tent map},
  author={Campos-Cant{\'o}n, I and Campos-Cant{\'o}n, E and Murgu{\'\i}a, JS and Rosu, HC},
  journal={Chaos, Solitons \& Fractals},
  volume={42},
  number={1},
  pages={12--16},
  year={2009},
  publisher={Elsevier}
}

@article{garcia2013difference,
  title={Difference map and its electronic circuit realization},
  author={Garc{\'\i}a-Mart{\'\i}nez, Moises and Campos-Cant{\'o}n, Isaac and Campos-Cant{\'o}n, Eric and {\v{C}}elikovsk{\`y}, S},
  journal={Nonlinear Dynamics},
  volume={74},
  number={3},
  pages={819--830},
  year={2013},
  publisher={Springer}
}

@article{l2016electronically,
  title={Electronically-implemented coupled logistic maps},
  author={L’Her, Alexandre and Amil, Pablo and Rubido, Nicol{\'a}s and Marti, Arturo C and Cabeza, Cecilia},
  journal={The European Physical Journal B},
  volume={89},
  number={3},
  pages={81},
  year={2016},
  publisher={Springer}
}

@article{mhiri2019experimental,
  title={An experimental survey of chaos and symmetry breaking in coupled and driven logistic maps},
  author={Mhiri, Houssem and Tian, Moyi and Wynne, Erin and Jones, Sean and Mareno, A and English, Lars Q},
  journal={European Journal of Physics},
  volume={40},
  number={6},
  pages={065802},
  year={2019},
  publisher={IOP Publishing}
}

@article{gutierrez2025non,
  title={Non-trivial generation and transmission of information in electronically designed logistic-map networks},
  author={Guti{\'e}rrez, Carac{\'e} and Cabeza, Cecilia and Rubido, Nicol{\'a}s},
  journal={Chaos: An Interdisciplinary Journal of Nonlinear Science},
  volume={35},
  number={3},
  year={2025},
  publisher={AIP Publishing}
}

@article{lee2003minimal,
  title = {Minimal Brownian Ratchet: An Exactly Solvable Model},
  author = {Lee, Youngki and Allison, Andrew and Abbott, Derek and Stanley, H. Eugene},
  journal = {Phys. Rev. Lett.},
  volume = {91},
  issue = {22},
  pages = {220601},
  numpages = {4},
  year = {2003},
  month = {Nov},
  publisher = {American Physical Society}
}

@article{parrondianMarkovChains2026,
  title={Entropic Cost and Geometric Bounds of Parrondian Markov Chains},
  author={Rodrigo C. L. Bruni and Pires, Marcelo A and Queir{\'o}s, Silvio M Duarte},
  journal={Submitted},
  year={2026},
}

@article{leyva2025local,
  title={Local predictors of explosive synchronization with ordinal methods},
  author={Leyva, Inmaculada and Almendral, Juan A and Letellier, Christophe and Sendi{\~n}a-Nadal, Irene},
  journal={Entropy},
  volume={27},
  number={2},
  pages={113},
  year={2025},
  publisher={MDPI}
}

@article{rossler1979equation,
  title={An equation for hyperchaos},
  journal={Physics Letters A},
  volume={71},
  number={2-3},
  pages={155--157},
  year={1979},
  publisher={Elsevier}
}

@article{lai2024two,
  title={Two-dimensional discrete memristive oscillatory hyperchaotic maps with diverse dynamics},
  author={Lai, Qiang and Yang, Liang and Chen, Guanrong},
  journal={IEEE Transactions on Industrial Electronics},
  volume={72},
  number={1},
  pages={969--979},
  year={2024},
  publisher={IEEE}
}

@article{lai2023design,
  title={Design and performance analysis of discrete memristive hyperchaotic systems with stuffed cube attractors and ultraboosting behaviors},
  author={Lai, Qiang and Yang, Liang and Chen, Guanrong},
  journal={IEEE Transactions on Industrial Electronics},
  volume={71},
  number={7},
  pages={7819--7828},
  year={2023},
  publisher={IEEE}
}

\end{document}